\documentclass[journal]{IEEEtran}
\usepackage{amsmath,amsfonts,amssymb}
\usepackage{algorithmic}
\usepackage{algorithm}
\usepackage{array}
\usepackage[caption=false,font=normalsize,labelfont=sf,textfont=sf]{subfig}
\usepackage{textcomp}
\usepackage{stfloats}
\usepackage{url}
\usepackage{verbatim}
\usepackage{graphicx}
\usepackage{cite}
\usepackage{booktabs}
\usepackage[table]{xcolor}
\definecolor{oursgreen}{RGB}{221,243,221}
\usepackage{multirow}
\usepackage{capt-of}
\usepackage[colorlinks=true,citecolor=blue,linkcolor=black,urlcolor=blue]{hyperref}
\newlength{\tbMeth}\newlength{\tbArch}\newlength{\tbPar}\newlength{\tbGmac}\newlength{\tbCer}\newlength{\tbLm}
\newcommand{\tbmaxwidth}[3]{\settowidth{#1}{#2}\settowidth{\dimen0}{#3}\ifdim\dimen0>#1\setlength{#1}{\dimen0}\fi}
\newcommand{\tbsetwidths}{%
  \settowidth{\tbMeth}{Gowda \& Miller (\textit{ACL Findings'26})~[00]}%
  \settowidth{\tbArch}{SPD covariance features + TDS conv.}%
  \tbmaxwidth{\tbPar}{\textbf{109.00M}}{\textbf{Params}}%
  \tbmaxwidth{\tbGmac}{$\approx$5440$^{*}$}{\textbf{GMAC/s}}%
  \tbmaxwidth{\tbCer}{\textbf{39.01 $\pm$ 4.97}}{Greedy}%
  \tbmaxwidth{\tbLm}{\textbf{30.23 $\pm$ 5.52}}{+6-gram char-LM}}
\begin{document}

\title{TypeBridge: Bridging Electrode Geometry and Temporal Dynamics for Continuous sEMG Typing Across Users}

\author{Chenhao~Wu,~\IEEEmembership{Member,~IEEE,}
Satoshi~Konishi,
Wuqiang~Yang,~\IEEEmembership{Fellow,~IEEE,}
Hiroshi~Onoda,
Hironori~Washizaki,~\IEEEmembership{Senior Member,~IEEE,}
Tetsuya~Ogata,~\IEEEmembership{Fellow,~IEEE,}
and Jiang~Liu,~\IEEEmembership{Senior Member,~IEEE}
\thanks{Chenhao Wu, Hironori Washizaki, Tetsuya Ogata, and Jiang Liu are with the Graduate School of Fundamental Science and Engineering, Waseda University, Tokyo, Japan (e-mail: wuchenhao@toki.waseda.jp; washizaki@waseda.jp; ogata@waseda.jp; jiang@waseda.jp). (\textit{Corresponding author: Chenhao Wu.})}
\thanks{Satoshi Konishi is with KDDI Research Inc., Saitama, Japan (e-mail: sa-konishi@kddi.com)}%
\thanks{Wuqiang Yang is with the University of Manchester, Manchester, UK (e-mail: wuqiang.yang@manchester.ac.uk)}
\thanks{Hiroshi Onoda is with the Graduate School of Environment and Energy Engineering, Waseda University, Tokyo, Japan (e-mail: onoda@waseda.jp)}}%

\markboth{Journal of \LaTeX\ Class Files,~Vol.~14, No.~8, August~2021}%
{Shell \MakeLowercase{\textit{et al.}}: A Sample Article Using IEEEtran.cls for IEEE Journals}


\maketitle

\begin{abstract}
Wrist-worn surface electromyography (sEMG) enables text entry on wearable devices without cameras or a “physical” keyboard. However, continuous typing is difficult to decode across users because muscle signals vary with the wearer and sensor placement, while successive keystrokes overlap in time. Continuous processing must also be efficient. We present TypeBridge, which adapts signal statistics, preserves electrode geometry, and models typing dynamics. TypeBridge uses preceding unlabeled signals to adapt each wrist's channel statistics, then applies an ordered cycle-graph encoder to capture local activity while preserving its position around the wrist. A duration-aware Mamba-2 backbone and gated attention integrate information from both wrists over time for character decoding. On the official \textit{emg2qwerty} test set, TypeBridge achieves a cross-user character error rate of 35.90\% with greedy decoding and 27.08\% with a 6-gram character language model, at a neural computation cost of 0.230 GMAC/s. With user-specific personalization, the error rate reaches 3.24\% with the language model. These results show accurate and efficient continuous text input for wearable consumer devices.
\end{abstract}


\section{Introduction}
\begin{figure}[!t]
\centering
\includegraphics[width=0.8\linewidth]{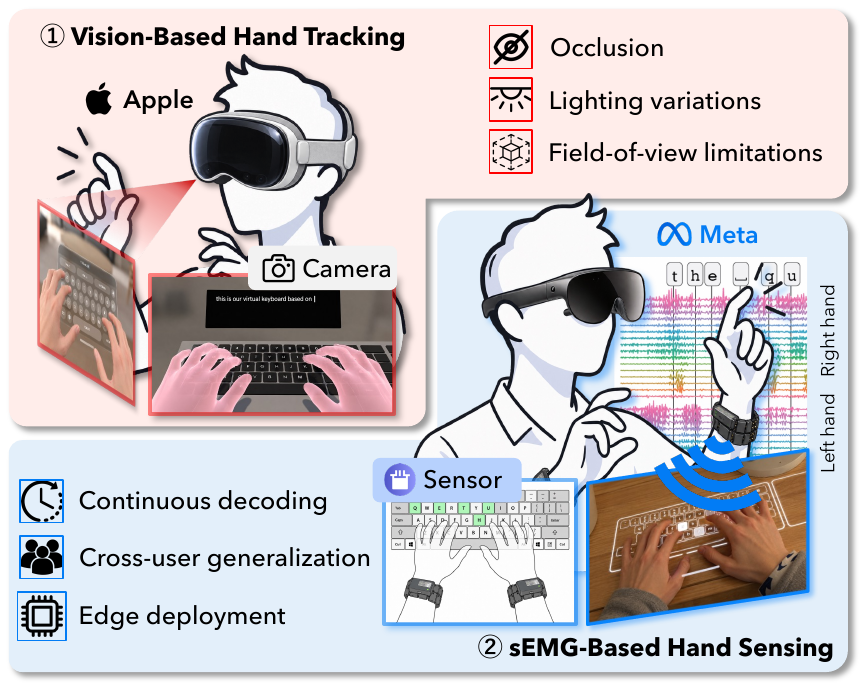}
\caption{Comparison of vision-based hand tracking and sEMG-based hand sensing paradigms for wearable text input.}
\label{fig:sensing_paradigms}
\end{figure}

\IEEEPARstart{W}{earable} displays bring messaging, navigation, and virtual workspaces into daily life. The International Data Corporation (IDC) forecasts global shipments of optical see-through display glasses to grow from 3.0 million units in 2026 to 12.2 million in 2030~\cite{ubrani2026smart}. As this market grows, convenient text input becomes increasingly important for everyday use. Fig.~\ref{fig:sensing_paradigms} illustrates two different approaches to wearable input. Apple Vision Pro uses cameras to track eyes and hands for interaction with a virtual keyboard. This approach requires the hands to remain visible to the cameras, limiting input when they are blocked or outside the tracking area~\cite{apple2026gestures}. Meta Ray-Ban Display instead uses a wristband to detect small hand gestures for device control through surface electromyography (sEMG)~\cite{meta2025display}. By sensing wrist muscle activity without visual tracking, sEMG offers a promising method for continuous text input on wearable devices~\cite{mehrabi2026snn,li2026realtimesemg,li2025gesturefree,wu2026calibration}.

However, this sensing method cannot ensure reliable decoding of continuous typing. During rapid typing, muscle activity for each keystroke depends on the preceding and following movements. Differences in physiology, wristband placement, and typing behavior also change the recorded signals across users and sessions~\cite{botros2025crossuser,wang2024electrodelocations,olsen2025wristplacement,qiu2026distillation}. These variations make the same keypress difficult to recognize consistently. Character-level language models (LMs) can use textual context to reduce decoding errors~\cite{sivakumar2024emg2qwerty}. However, a more plausible sentence does not necessarily match the user's actual keystrokes~\cite{levy2026noninvasive}. The challenge is therefore how to combine sEMG representation with linguistic context, using language priors to resolve ambiguity while preserving the user's actual input.

Meta Reality Labs introduced \textit{emg2qwerty}, a large-scale benchmark for cross-user and personalized decoding of continuous sEMG typing. Its baseline combines spectrogram features, time-depth separable (TDS) convolutions, and connectionist temporal classification (CTC) to recover text without predefined keystroke boundaries, but accuracy drops sharply on unseen users~\cite{sivakumar2024emg2qwerty,graves2006connectionist}. SplashNet improves generalization through rolling time normalization and aggressive channel masking, while sharing encoder weights across both wrists to reduce model size~\cite{hadidi2026splashnet}. However, its feature-wise normalization does not explicitly align correlations between raw electrode channels. Mehlman et al. explored an alternative route by increasing model capacity to improve decoding accuracy, scaling a Transformer to 109M parameters. Training such a large teacher is computationally demanding, as full self-attention has quadratic complexity in sequence length. Although knowledge distillation transfers much of the teacher's accuracy to smaller students with 2.2M and 5.4M parameters, reducing model size does not eliminate the cost of continuous inference~\cite{mehlman2025scaling}. Under full-window streaming inference, the students repeatedly process the entire input window for each output, limiting their suitability for low-power devices. For wearable sEMG interfaces, computational cost is an important consideration for continuous on-device processing~\cite{fasulo2026tinymyo}. Ortone et al. addressed this computational bottleneck with a convolution--S4D architecture. Strided temporal convolutions extract short-term features and downsample the sequence, while a lower-rate state-space model tracks longer-term context. This reduces the frequency of recurrent updates and enables real-time execution on STM32 microcontrollers~\cite{ortone2026efficient}. However, its front end mixes electrode channels through fully connected layers, leaving local relationships around the electrode ring implicit. It also lacks explicit alignment of raw cross-channel statistics across users. Therefore, it is necessary to account for differences across users and the spatial arrangement of electrodes while decoding continuous typing efficiently.

To address these challenges, we introduce TypeBridge, a framework for continuous sEMG typing across users. TypeBridge connects recording adaptation with spatial and temporal modeling to decode typing accurately and efficiently. It first uses adaptive whitening (AW) to align the joint statistics of electrode signals from each wrist. By estimating these statistics from preceding unlabeled activity, AW adapts the input to each recording without labeled calibration or network updates. The adapted signals are then converted into spectral and nonlinear waveform features and encoded on cycle graphs. These graphs model interactions between neighboring electrodes, while an ordered readout preserves where activity occurs around the wrist. The two wrist representations are fused to capture hand coordination. A duration-aware Mamba-2 backbone integrates these spatial representations over time with state-space updates that scale more efficiently with sequence length than full Transformer self-attention~\cite{dao2024transformers}. gated attention (GA) provides direct access to earlier representations, complementing the recurrent state. Both components use only the samples received so far, and CTC decoding produces the character sequence.
Our main contributions are:
\begin{itemize}
\item \textbf{Calibration-free adaptive whitening.} We design AW for continuous sEMG decoding to align cross-electrode statistics using preceding unlabeled activity, without labeled calibration or network updates.
\item \textbf{Position-preserving cycle-graph encoding.} To the best of our knowledge, we introduce the first graph-based encoder for continuous wrist-sEMG typing, preserving spatial muscle-activity patterns.
\item \textbf{Duration-aware temporal decoding.} We combine Mamba-2 with GA for efficient temporal decoding. Duration-scaled state updates and access to earlier representations help balance recognition accuracy and computational cost.
\item \textbf{Efficient sEMG typing for consumer wearables.} Among the compared models below 1~GMAC/s, TypeBridge achieves the lowest LM-assisted CER in both generalized and personalized settings.
\end{itemize}

\begin{figure*}[!t]
\centering
\includegraphics[width=0.9\linewidth]{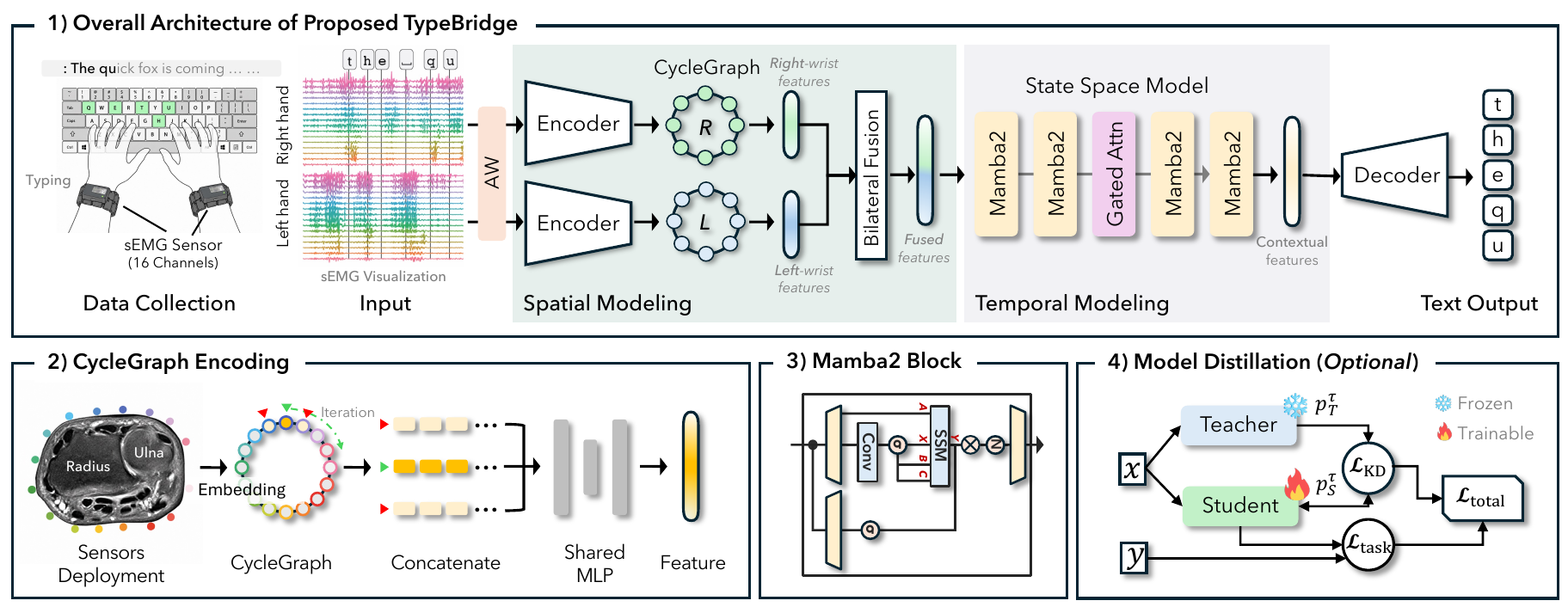}
\caption{Overview of TypeBridge for continuous sEMG typing across users. (1) Signals from both wrists are processed by adaptive whitening (AW), CycleGraph encoding, and bilateral fusion. Mamba-2 and gated attention then integrate temporal context for CTC-based text decoding. (2) The order-preserving CycleGraph encoder. (3) The Mamba-2 block. (4) Optional teacher–student knowledge distillation (KD).}
\label{fig:framework}
\end{figure*}

\section{Related Work}
\subsection{Wrist-Worn sEMG Interfaces and Continuous Text Entry}
Early sEMG interfaces showed that forearm muscle signals can distinguish fine finger movements, including presses, taps, and lifts~\cite{saponas2008demonstrating}. Later work extended this capability to real-time gestures performed with free or occupied hands~\cite{saponas2009enabling} and examined how to maintain recognition after removing and re-applying the sensor band~\cite{saponas2010making}. Recent studies have also explored cross-user gesture recognition and real-time processing on wearable hardware~\cite{botros2025crossuser,mehrabi2026snn,shi2024multiuser,rohr2025fmgemg,wu2026myoflow}. These advances offer different approaches to text entry. MyoKey uses arm orientation to navigate a virtual QWERTY keyboard and sEMG gestures to select characters~\cite{shatilov2022myokey}. Another approach recognizes the muscle activity associated with typing itself. ArmIn detects and classifies individual keystrokes and then applies word-level correction~\cite{yang2018armin}. Crouch et al. used temporal neural networks to reconstruct text from natural typing signals, where keystrokes occur at irregular intervals and often overlap~\cite{crouch2021natural}. Together, these studies show how sEMG can support text entry through gesture-based selection and continuous typing recognition.

Extending sEMG interfaces across users requires datasets and evaluation protocols that capture variation between people and recordings. EMGBench studies generalization and adaptation across multiple sEMG datasets~\cite{yang2024emgbench}, while emg2pose provides large-scale wrist-sEMG recordings for hand-pose estimation~\cite{salter2024emg2pose}. For continuous typing, \textit{emg2qwerty} introduced bilateral wrist recordings from 108 users and established generalized and personalized evaluation protocols~\cite{sivakumar2024emg2qwerty}. Its baseline uses CTC to decode character sequences without predefined keystroke boundaries~\cite{graves2006connectionist}. Subsequent work has improved this task from different directions. SplashNet addressed cross-user signal variation through rolling time normalization, aggressive channel masking, and a split-and-share wrist encoder~\cite{hadidi2026splashnet}. Mehlman et al. improved recognition by scaling Transformer models and distilling their performance into smaller models~\cite{mehlman2025scaling}. Ortone et al. combined processing at different timescales to reduce the cost of continuous decoding and demonstrated execution on microcontrollers~\cite{ortone2026efficient}. Together, these studies highlight the importance of both cross-user adaptation and efficient temporal processing. They also motivate further study of how the spatial relationships among wrist electrodes can support continuous typing recognition.

\subsection{Graph-Based Spatial Modeling for sEMG Recognition}
Multi-channel sEMG contains spatial information because electrodes at different locations capture different, partially overlapping patterns of muscle activity. Graph models use this structure by representing electrodes as nodes and their relationships as edges. For high-density sEMG, Xu et al. combined spatial and temporal graph convolution for cross-user gesture recognition~\cite{xu2023cross}, while Massa et al. refined graph connections to improve recognition and reduce computation~\cite{massa2023explainable}. Lee et al. further modeled both the spatial proximity of electrodes and the temporal relationships between signals~\cite{lee2025emggraph}. Graph-based methods have also been applied to wearable armbands: Vipulanandan et al. studied real-time gesture recognition using an eight-electrode device~\cite{vipulanandan2024graph}, while a spatial partitioning approach combined graph-based sEMG features with other sensor information~\cite{armband2024spatial}. Attention has also been used to learn relationships among sEMG channels for gesture recognition~\cite{zhou2025hand}. These studies show that modeling electrode relationships can support gesture recognition across different sensor arrangements. Continuous wrist-sEMG typing builds on this insight but poses a different task: the decoder must recover a character sequence from ongoing activity. For an electrode ring, both neighboring channels and the location of their activity may therefore provide useful information for spatial encoding.

\subsection{State-Space Models for sEMG Sequence Decoding}
State-space models (SSMs) provide an efficient approach to modeling temporal dependencies in long sequences. S4 introduced structured state-space layers for long-range sequence modeling~\cite{gu2021efficiently}. Mamba made the state-space parameters input-dependent, allowing the model to select information over time with computation that scales linearly with sequence length~\cite{gu2023mamba}. Mamba-2 further developed this approach through a connection between state-space models and structured attention~\cite{dao2024transformers}. Recent studies have applied SSMs to several sEMG tasks. MoEMba combined selective state-space modeling with channel attention for high-density sEMG gesture recognition~\cite{shabanpour2025moemba}, while EMamba combined topology-preserving signal representations with convolutional and state-space layers for gesture recognition~\cite{zhang2026emamba}. For continuous motion prediction, Sun et al. used a bidirectional Mamba model to integrate sEMG and mechanomyography signals~\cite{sun2026mamba}. For continuous typing, Ortone et al. combined local processing with lower-rate state-space modeling for \textit{emg2qwerty} decoding and demonstrated execution on microcontrollers~\cite{ortone2026efficient}. TypeBridge addresses cross-user typing by adapting recording statistics before spatial encoding, preserving activity positions around electrode ring, and integrating these representations over time.
\section{Methodology}
\label{sec:method}

TypeBridge decodes continuous typing from bilateral wrist sEMG through recording adaptation, spatial encoding, and temporal modeling. As shown in Fig.~\ref{fig:framework}, the signals from each wrist are first processed by adaptive whitening and converted into spectral and waveform features. A cycle-graph encoder then captures local relationships between electrodes while preserving their positions around the wrist. The two wrist representations are fused and passed to a duration-aware Mamba-2 backbone with gated attention to integrate typing activity over time. Finally, CTC decoding maps the temporal representations to a character sequence.

\subsection{Adaptive Whitening and Feature Construction}
\label{sec:method-whitening}

sEMG statistics vary across users and recordings. To adapt the joint channel statistics before feature extraction, TypeBridge estimates a whitening transform for each wrist from preceding unlabeled activity.

Let $\mathbf{x}^{(w)}_s\in\mathbb{R}^{E}$ denote sample $s$ from wrist $w\in\{L,R\}$, with $E=16$ ordered electrodes. The signals are sampled at 2~kHz. Each 4-s target interval is paired with 0.9~s of left context. For input window $i$, we estimate the reference second moment from at most $P=15$ preceding 4-s blocks. These blocks end before the input window begins. When valid history is available,
\begin{align}
\mathcal{P}_i
&=
\{b\in\mathbb{Z}:\max(0,i-P)\le b<i\},
\nonumber\\
\boldsymbol{\Sigma}^{(w)}_i
&=
\frac{
\sum_{b\in\mathcal{P}_i}
\sum_{s\in\mathcal{H}_b}
\mathbf{x}^{(w)}_s\mathbf{x}^{(w)\top}_s
}{
\sum_{b\in\mathcal{P}_i}|\mathcal{H}_b|
},
\label{eq:ref_moment}
\end{align}
where $\mathcal{P}_i$ contains the selected block indices and $\mathcal{H}_b$ contains the valid samples in block $b$, excluding padding. The reference covers up to 60~s of unlabeled history. The scale-adjusted whitening transform is
\begin{align}
\mathbf{R}^{(w)}_i
&=
\boldsymbol{\Sigma}^{(w)}_i
+
\lambda
\frac{\operatorname{tr}(\boldsymbol{\Sigma}^{(w)}_i)}{E}
\mathbf{I}_E,
\label{eq:reg_moment}\\
\mathbf{A}^{(w)}_i
&=
\alpha(\mathbf{R}^{(w)}_i)^{-1/2},
\qquad
\widetilde{\mathbf{x}}^{(w)}_s
=
\mathbf{A}^{(w)}_i\mathbf{x}^{(w)}_s.
\label{eq:whitening}
\end{align}
Here, $\mathbf{R}^{(w)}_i$ is the regularized reference matrix, $\mathbf{A}^{(w)}_i$ is the whitening matrix, $\mathbf{I}_E$ is the identity matrix, and $\operatorname{tr}(\cdot)$ denotes the matrix trace. We used $\lambda=0.1$ to stabilize low-variance directions, and $\alpha=11.6$ adjusts the signal scale using the median session-level root-mean-square (RMS) amplitude of the training users. With no valid history, $\mathbf{A}^{(w)}_i=\mathbf{I}_E$. The transform can mix channels, but its output retains the original channel indexing used by the subsequent cycle graph.

The transformed signal enters spectral and waveform paths. The spectral path uses 33 learnable filters of length 64 and hop 16, initialized from a Hann-windowed Fourier basis. With sample indices relative to the input window, the log-power feature is
\begin{equation}
F^{(w)}_{t,e,f}
=
\log_{10}\!\left(
\left|
\sum_{n=0}^{63}
h_f[n]\widetilde{x}^{(w)}_{16t+n,e}
\right|^2
+
10^{-6}
\right).
\label{eq:logspec}
\end{equation}
Here, $t$, $e$, and $f$ index the frame, transformed channel, and frequency bin; $h_f[n]$ is the complex filter weight. Cumulative frame statistics standardize these features to $\widehat{\mathbf{F}}^{(w)}_{t,e}$. In parallel, a shared two-layer strided convolution, rolling temporal normalization, and a 24-dimensional projection produce waveform features $\mathbf{g}^{(w)}_{t,e}$.

The two paths are averaged over consecutive segments of up to four frames. Let $\mathcal{I}_u$ be the frame indices in segment $u$. The pooled features are
\begin{align}
\overline{\mathbf{F}}^{(w)}_{u,e}
&=
\frac{1}{|\mathcal{I}_u|}
\sum_{t\in\mathcal{I}_u}
\widehat{\mathbf{F}}^{(w)}_{t,e},
\nonumber\\
\overline{\mathbf{g}}^{(w)}_{u,e}
&=
\frac{1}{|\mathcal{I}_u|}
\sum_{t\in\mathcal{I}_u}
\mathbf{g}^{(w)}_{t,e},
\qquad
\overline{\mathbf{f}}^{(w)}_{u,e}
=
\left[
\overline{\mathbf{F}}^{(w)}_{u,e}
\,\Vert\,
\overline{\mathbf{g}}^{(w)}_{u,e}
\right].
\label{eq:feature_pooling}
\end{align}
Here, $\Vert$ denotes concatenation. Pooling gives a nominal feature rate of 31.25~Hz and is reset at the first frame that overlaps the target interval, separating context from scored representations. Before normalization, frame $t$ in both paths uses samples $[16t,16t+64)$. Normalization uses cumulative statistics from the current and preceding frames. The pooled features are then passed to the cycle-graph encoder.

\subsection{Order-Preserving Cycle-Graph Encoding}
\label{sec:method-graph}
For each token, TypeBridge represents the transformed channels of each wrist as the cycle graph $\mathcal{G}=(\mathcal{V},\mathcal{E}_G)$, with $\mathcal{V}=\{0,\ldots,E-1\}$ and $\mathcal{E}_G=\{(e,(e\pm1)\bmod E)\}$. The initial node feature combines the pooled spectrum with the projected waveform feature:
\begin{equation}
\mathbf{v}^{(w,0)}_{u,e}=\mathbf{W}_{n}\overline{\mathbf{F}}^{(w)}_{u,e}+\mathbf{b}_{n}+\overline{\mathbf{g}}^{(w)}_{u,e}\in\mathbb{R}^{d_n},
\label{eq:node_init}
\end{equation}
Here, $\mathbf{W}_n$ and $\mathbf{b}_n$ are the learnable projection weights and bias, and $d_n=24$ is the node feature dimension. Two graph blocks propagate information between adjacent electrodes. At layer $\ell$, the message to electrode $e$ is the mean of its two cyclic neighbors, followed by a residual update shared over all nodes and both wrists:
\begin{align}
\mathbf{m}^{(w,\ell)}_{u,e} &= \frac{1}{2}\Big(
\mathbf{v}^{(w,\ell)}_{u,(e-1)\bmod E}+\mathbf{v}^{(w,\ell)}_{u,(e+1)\bmod E}\Big),
\label{eq:message}\\
\mathbf{v}^{(w,\ell+1)}_{u,e} &= \mathbf{v}^{(w,\ell)}_{u,e}\nonumber\\
&\quad+\rho\,\operatorname{MLP}_{\ell}\Big(\big[\operatorname{LN}_{\mathrm{self}}(\mathbf{v}^{(w,\ell)}_{u,e});\,
\operatorname{LN}_{\mathrm{msg}}(\mathbf{m}^{(w,\ell)}_{u,e})\big]\Big),
\label{eq:node_update}
\end{align}
Here, $\mathbf{m}^{(w,\ell)}_{u,e}$ is the neighbor message, $\rho=0.1$, and $\operatorname{MLP}_{\ell}$ is the update multilayer perceptron (MLP). $\operatorname{LN}_{\mathrm{self}}$ and $\operatorname{LN}_{\mathrm{msg}}$ are separate layer normalizations. Because the same update is applied at every node, this propagation is equivariant to cyclic re-indexing. The ordered three-node neighborhood is then encoded without averaging its direction:
\begin{equation}
\begin{split}
\mathbf{q}^{(w)}_{u,e}=\operatorname{MLP}_{\mathrm{local}}\Big(\operatorname{LN}\big(\big[&
\mathbf{v}^{(w,2)}_{u,(e-1)\bmod E};\,
\mathbf{v}^{(w,2)}_{u,e};\\
&\mathbf{v}^{(w,2)}_{u,(e+1)\bmod E}\big]\big)\Big),
\end{split}
\label{eq:ordered_nbr}
\end{equation}
An ordered readout concatenates the 16 local features in electrode order and maps them to a wrist representation:
\begin{equation}
\mathbf{h}^{(w)}_u=\operatorname{MLP}_{\mathrm{readout}}\Big(\operatorname{LN}\big(
\operatorname{vec}(\mathbf{q}^{(w)}_{u,0},\ldots,\mathbf{q}^{(w)}_{u,E-1})\big)\Big)
\in\mathbb{R}^{192},
\label{eq:readout}
\end{equation}
Here, $\operatorname{vec}(\cdot)$ concatenates the local features in channel order. Unlike rotation averaging, this readout retains where an activation pattern occurs around the wrist. Small channel rolls from $\{-1,0,1\}$, drawn independently for each wrist during training, are used to improve tolerance to minor placement changes without imposing complete rotation invariance. All node, graph, and readout parameters are shared by the two wrists, which are stacked in the dataset's native channel order without mirroring; the shared ordered encoder therefore assumes a consistent cyclic indexing convention across wrists. Finally, the two wrist representations are fused after wrist-level encoding:
\begin{equation}
\begin{split}
\mathbf{z}_u=\operatorname{LN}\Big(\mathbf{W}_{f}\big[&
\mathbf{h}^{(L)}_u;\,\mathbf{h}^{(R)}_u;\,
|\mathbf{h}^{(L)}_u-\mathbf{h}^{(R)}_u|;\\
&\mathbf{h}^{(L)}_u\odot\mathbf{h}^{(R)}_u\big]+\mathbf{b}_{f}\Big)
\in\mathbb{R}^{384}.
\end{split}
\label{eq:fusion}
\end{equation}
Here, $\mathbf{W}_f$ and $\mathbf{b}_f$ are learnable fusion parameters, and $\odot$ and $|\cdot|$ denote element-wise multiplication and absolute value, respectively. This fusion combines wrist activity without explicit cross-wrist electrode pairings.

\subsection{Duration-Aware Mamba-2 Temporal Integration}
\label{sec:method-temporal}

Let $\mathbf{Z}=(\mathbf{z}_1,\ldots,\mathbf{z}_J)$ denote the fused spatial tokens from an input window, including both left context and the target interval. TypeBridge uses four Mamba-2 blocks and inserts a causal gated attention (GA) adapter after the second block. Each sublayer uses a pre-normalization residual connection, and a final LayerNorm produces the temporal representations.

Most tokens contain four feature frames. Because pooling is reset at the target boundary, the final context token contains one frame. To account for this difference, TypeBridge scales the Mamba-2 discretization step by the number of frames $c_u$ in token $u$. For head $h$,
\begin{align}
\delta_{u,h}
&=
c_u\,\operatorname{softplus}
\big(\widetilde{\delta}_{u,h}+b_{\delta,h}\big),
\label{eq:dt_scale}\\
\overline{a}_{u,h}
&=
\exp(\delta_{u,h}A_h),
\qquad
A_h=-\exp(\theta^{A}_h)<0.
\label{eq:decay}
\end{align}
Here, $\widetilde{\delta}_{u,h}$ is the input-dependent step parameter, $b_{\delta,h}$ is its learned bias, and $A_h$ controls state decay. Let $\boldsymbol{\xi}_{u,h}\in\mathbb{R}^{d_m}$ be the scan input and $\mathbf{H}^{\mathrm{ssm}}_{u,h}\in\mathbb{R}^{d_m\times N}$ be the recurrent state. The selective update is
\begin{align}
\mathbf{H}^{\mathrm{ssm}}_{u,h}
&=
\overline{a}_{u,h}\mathbf{H}^{\mathrm{ssm}}_{u-1,h}
+
\delta_{u,h}\boldsymbol{\xi}_{u,h}
\mathbf{B}_{u,g(h)}^{\top},
\label{eq:ssm_state}\\
\mathbf{y}_{u,h}
&=
\mathbf{H}^{\mathrm{ssm}}_{u,h}\mathbf{C}_{u,g(h)}
+D_h\boldsymbol{\xi}_{u,h},
\label{eq:ssm_out}
\end{align}
Here, $N$ is the state dimension, $g(h)$ maps head $h$ to its Mamba-2 group, and $\mathbf{B}_{u,g(h)},\mathbf{C}_{u,g(h)}\in\mathbb{R}^{N}$ are input-dependent parameters shared within that group. $D_h$ is the learned skip coefficient. Scaling $\delta_{u,h}$ changes both state decay and input integration according to the token's frame count. A single Mamba-2 block is written as
\begin{equation}
\mathbf{X}^{k+1}
=
\mathbf{X}^{k}
+
\mathcal{M}_{k}\big(
\operatorname{LN}_{k}(\mathbf{X}^{k});\mathbf{c}
\big),
\qquad
\mathbf{c}=(c_1,\ldots,c_J),
\label{eq:mamba_block}
\end{equation}
where $\mathbf{X}^{0}=\mathbf{Z}$, and $\mathcal{M}_{k}$ denotes the $k$-th Mamba-2 block. The attention adapter is applied after the second block.

The recurrent state summarizes earlier activity, while gated attention provides direct access to earlier representations within the current window. The adapter projects normalized features into queries, keys, and values across eight heads, each with dimension $d_a=48$. Rotary position embeddings are applied to the queries and keys. For attention head $r$,
\begin{equation}
\mathbf{o}_{u,r}
=
\sum_{j\leq u}
\frac{
\exp\big(
\widetilde{\mathbf{q}}_{u,r}^{\top}
\widetilde{\mathbf{k}}_{j,r}/\sqrt{d_a}
\big)
}{
\sum_{j'\leq u}
\exp\big(
\widetilde{\mathbf{q}}_{u,r}^{\top}
\widetilde{\mathbf{k}}_{j',r}/\sqrt{d_a}
\big)
}
\mathbf{v}_{j,r}.
\label{eq:causal_attn}
\end{equation}
Here, $\widetilde{\mathbf{q}}_{u,r}$ and $\widetilde{\mathbf{k}}_{j,r}$ are the position-encoded query and key, and $\mathbf{v}_{j,r}$ is the value. The causal condition $j\leq u$ limits attention to the current and earlier tokens. During inference, the adapter output is
\begin{equation}
\mathbf{X}'_{u}
=
\mathbf{X}_{u}
+
\tanh(\gamma)\left(
\mathbf{W}_{o}
\big[\mathbf{o}_{u,1};\ldots;\mathbf{o}_{u,8}\big]
+\mathbf{b}_{o}
\right).
\label{eq:gated_residual}
\end{equation}
Here, $\mathbf{W}_{o}$ and $\mathbf{b}_{o}$ are the output projection weights and bias. The scalar gate $\gamma$ is initialized to zero, and so the adapter initially acts as an identity mapping. During window-stitch inference, the temporal state is reset for each 4-s target interval and conditioned on its 0.9-s left context. The context tokens are used for temporal modeling, while only the target tokens are passed to the CTC output sequence.

\subsection{CTC Training and Sequence Decoding}
\label{sec:method-ctc}

For each target token, the prediction head maps its temporal representation to a distribution over 98 key classes and the CTC blank. The left-context tokens condition the temporal representation but are excluded from the output sequence, leaving $U=125$ output steps for each 4-s target interval. Given an input window $\mathcal{X}_i$ and its target sequence $\mathbf{y}$, the CTC loss is
\begin{equation}
\mathcal{L}_{\mathrm{CTC}}
=
-\log
\sum_{\boldsymbol{\pi}\in\mathcal{C}^{-1}(\mathbf{y})}
\prod_{u=1}^{U}p_u(\pi_u),
\label{eq:ctc_loss}
\end{equation}
where $p_u$ is the predicted distribution at step $u$, $\boldsymbol{\pi}$ is an alignment path, and the CTC collapse operator $\mathcal{C}$ merges consecutive repeated labels and removes blanks. CTC learns sequences without predefined keystroke boundaries.

For session-level evaluation, posterior sequences from successive target intervals are concatenated and decoded once, without inserting blanks at window boundaries. The decoder accounts for editing keys during scoring.

\subsection{Dual-Mode Temporal Distillation}
\label{sec:method-distillation}

As an optional training strategy, dual-mode temporal distillation uses the same temporal network as both a causal student and a full-context teacher. The student retains the causal attention mask, whereas the teacher removes this mask within the current window while sharing all model parameters. Both modes are supervised by CTC, and the teacher posterior is detached when supervising the student. Because the full-context mode tends to emit characters earlier, its posterior is shifted by $\Delta=2$ tokens before alignment. Let $\mathbf{p}^{\mathrm{c},T}_{u}$ and $\mathbf{p}^{\mathrm{f},T}_{u}$ denote the causal and full-context posteriors at temperature $T$. The distillation objective over valid scored tokens is
\begin{equation}
\mathcal{L}_{\mathrm{KD}}
=
\frac{1}{|\Omega_i|}
\sum_{u\in\Omega_i}
\operatorname{KL}\big(
\mathbf{p}^{\mathrm{f},T}_{u-\Delta}
\,\Vert\,
\mathbf{p}^{\mathrm{c},T}_{u}
\big),
\label{eq:kd_loss}
\end{equation}
where $\operatorname{KL}(\cdot\,\Vert\,\cdot)$ denotes the Kullback--Leibler (KL) divergence and $\Omega_i=\{u:\Delta<u\leq U_i\}$ contains the scored tokens for which a shifted teacher posterior exists.
The complete training loss is
\begin{equation}
\mathcal{L}
=
\mathcal{L}^{\mathrm{c}}_{\mathrm{CTC}}
+
\mathcal{L}^{\mathrm{f}}_{\mathrm{CTC}}
+
\lambda_{\mathrm{KD}}T^2\mathcal{L}_{\mathrm{KD}},
\label{eq:total_training_loss}
\end{equation}
where $\lambda_{\mathrm{KD}}=0.5$ and $T=1$. The full-context pass is used only during training. Inference retains the causal branch alone, introducing no additional parameters or future input.

\section{Dataset and Experimental Setup}
\label{sec:experimental_setup}

We evaluate TypeBridge on \emph{emg2qwerty}~\cite{sivakumar2024emg2qwerty}, which includes 1,135 continuous typing sessions from 108 users. Each session records bilateral wrist sEMG at 2~kHz using 16 electrodes per wrist as participants type on a physical QWERTY keyboard. For method development, 80 users are allocated for training and 16 unseen users for model selection and attention analysis. After finalizing the design, we retrain the generalized model using the official training split of 837 sessions from 96 users, with 192 validation sessions from the same users, and evaluate it on the official test set of 16 sessions from eight unseen users (4.52~h and 72,441 reference characters). For personalization, the generalized model is adapted to each test user using 8--10 training sessions and two validation sessions, with the same two held-out sessions used for testing. Performance is measured by CER, reported as the mean and standard deviation across users.

The generalized model is trained for 72,000 updates with a batch size of 32 using AdamW, an initial learning rate of $10^{-3}$, weight decay of $10^{-2}$, and gradient clipping at 1.0. The learning rate is warmed up for 4,800 updates and then cosine-decayed to $10^{-6}$. Training uses bfloat16 precision, independent cyclic channel rolls of at most one electrode per wrist, channel masking, and time--frequency masking. The final checkpoint is used for generalized testing. Personalized models are initialized from this checkpoint and fine-tuned for 12,000 updates with a base learning rate of $10^{-4}$. The best checkpoint is selected by validation CER, and results are averaged over three seeds. At inference, we report both greedy decoding and beam search using the official character-level 6-gram language model with a beam width of 50, an LM weight of 2, and an insertion reward of 2. Performance numbers for all comparison methods are taken from their official publications or released evaluation records. Each model is trained on a single NVIDIA GeForce RTX~5090 GPU.

\section{Results and Analysis}
\subsection{Generalized and Personalized Recognition}
\label{sec:recognition_results}

\begin{figure*}[!tp]
\centering
\includegraphics[width=0.9\linewidth]{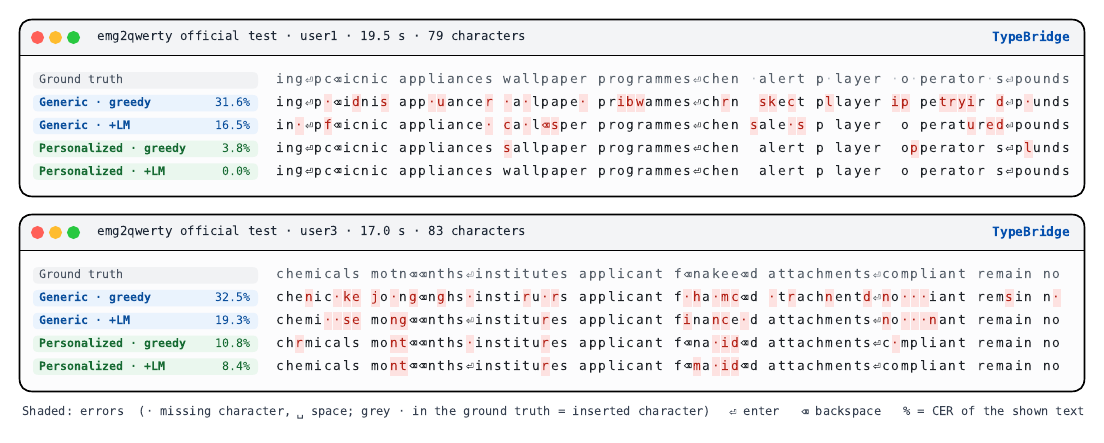}
\caption{Example transcriptions for two test users using generalized and personalized TypeBridge with greedy and 6-gram language-model decoding.}
\label{fig:decoding_examples}
\end{figure*}

\begin{figure}[!t]
\centering
\includegraphics[width=0.95\linewidth]{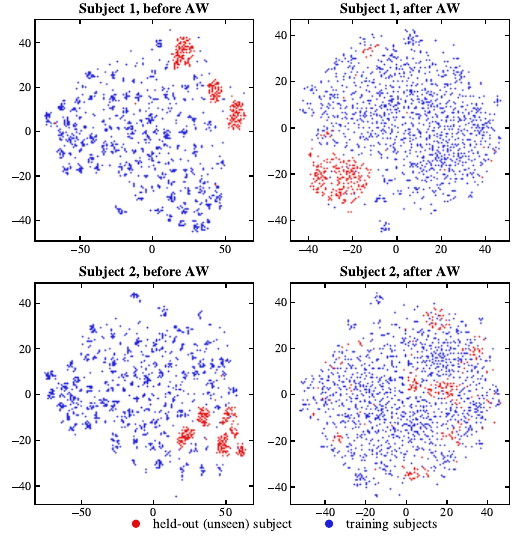}
\caption{t-SNE visualization of 4-s sEMG blocks from training users and two unseen users before and after AW.}
\label{fig:aw_tsne}
\end{figure}

\begin{table*}[!tp]
\centering
\caption{Comparison with prior continuous sEMG typing models under the generalized setting.}
\label{tab:generic_results}
\footnotesize
\tbsetwidths
\setlength{\tabcolsep}{6pt}
\renewcommand{\arraystretch}{1.05}
\begin{tabular}{@{}w{l}{\tbMeth} w{l}{\tbArch} w{r}{\tbPar} w{c}{\tbGmac} w{c}{\tbCer} w{c}{\tbLm}@{}}
\toprule
\multirow{2}{*}{\textbf{Method}} & \multirow{2}{*}{\textbf{Architecture}} & \multirow{2}{*}{\textbf{Params}} & \multirow{2}{*}{\textbf{GMAC/s}} & \multicolumn{2}{c}{\textbf{CER (\%)}$\downarrow$} \\
\cmidrule(l){5-6}
 & & & & Greedy & +6-gram char-LM \\
\midrule
TDS (\textit{NeurIPS'24})~\cite{sivakumar2024emg2qwerty} & TDS convolution & 5.30M & $\approx$1.05 & 55.38 & 51.78 $\pm$ 4.61 \\
\addlinespace[2pt]
SplashNet (\textit{NeurIPS'25})~\cite{hadidi2026splashnet} & Split-and-share TDS conv. & 2.58M & 1.19 & 44.78 & 35.67 $\pm$ 6.79 \\
SplashNet-mini (\textit{NeurIPS'25})~\cite{hadidi2026splashnet} & Split-and-share TDS conv. & 1.38M & 0.61 & 45.26 & 36.41 $\pm$ 7.30 \\
\addlinespace[2pt]
Mehlman et al.: Tiny (\textit{TMLR'25})~\cite{mehlman2025scaling} & Conv. + Transformer & 2.20M & $\approx$162$^{*}$ & 35.9 $\pm$ 0.9 & -- \\
Mehlman et al.: Small (\textit{TMLR'25})~\cite{mehlman2025scaling} & Conv. + Transformer & 5.40M & $\approx$312$^{*}$ & 35.2 $\pm$ 1.1 & -- \\
Mehlman et al.: Large (\textit{TMLR'25})~\cite{mehlman2025scaling} & Conv. + Transformer & 109.00M & $\approx$5440$^{*}$ & 30.5 $\pm$ 0.6 & -- \\
\addlinespace[2pt]
TC+S4D: small (\textit{BSPC'26})~\cite{ortone2026efficient} & Temporal conv. + S4D & 0.39M & 0.013 & 47.1 $\pm$ 0.7 & 39.5 $\pm$ 0.3 \\
TC+S4D: medium (\textit{BSPC'26})~\cite{ortone2026efficient} & Temporal conv. + S4D & 0.69M & 0.032 & 44.9 $\pm$ 0.3 & 37.0 $\pm$ 0.3 \\
S4D: large (\textit{BSPC'26})~\cite{ortone2026efficient} & S4D & 1.28M & 0.18 & 42.7 $\pm$ 0.6 & 34.0 $\pm$ 0.7 \\
\addlinespace[2pt]
MyoCodec (\textit{arXiv'26})~\cite{lee2026myocodec} & MyoCodec + causal Transformer & -- & -- & 50.47 & 45.77 \\
\midrule
\rowcolor{oursgreen}\textbf{TypeBridge-Tiny (Ours)} & \textbf{AW + Graph + SSM + KD} & \textbf{0.65M} & \textbf{0.0665} & \textbf{39.01 $\pm$ 4.97} & \textbf{30.23 $\pm$ 5.52} \\
\rowcolor{oursgreen}\textbf{TypeBridge (Ours)} & \textbf{AW + Graph + SSM} & \textbf{4.96M} & \textbf{0.230} & \textbf{35.90 $\pm$ 3.65} & \textbf{27.08 $\pm$ 4.22} \\
\bottomrule
\end{tabular}

\vspace{2pt}
\begin{minipage}{\textwidth}
\centering\footnotesize
$^{*}$ Not reported in the original paper; estimated by Ortone et al.~\cite{ortone2026efficient} at a 100 Hz output rate (Large: computed by us following the same method).\par
\end{minipage}
\end{table*}

\begin{table*}[!tp]
\centering
\caption{Comparison with prior continuous sEMG typing models under the personalized setting.}
\label{tab:personalized_results}
\footnotesize
\tbsetwidths
\setlength{\tabcolsep}{6pt}
\renewcommand{\arraystretch}{1.05}
\begin{tabular}{@{}w{l}{\tbMeth} w{l}{\tbArch} w{r}{\tbPar} w{c}{\tbGmac} w{c}{\tbCer} w{c}{\tbLm}@{}}
\toprule
\multirow{2}{*}{\textbf{Method}} & \multirow{2}{*}{\textbf{Architecture}} & \multirow{2}{*}{\textbf{Params}} & \multirow{2}{*}{\textbf{GMAC/s}} & \multicolumn{2}{c}{\textbf{CER (\%)}$\downarrow$} \\
\cmidrule(l){5-6}
 & & & & Greedy & +6-gram char-LM \\
\midrule
TDS (\textit{NeurIPS'24})~\cite{sivakumar2024emg2qwerty} & TDS convolution & 5.30M & $\approx$1.05 & 11.28 & 6.95 $\pm$ 3.61 \\
\addlinespace[2pt]
SplashNet (\textit{NeurIPS'25})~\cite{hadidi2026splashnet} & Split-and-share TDS conv. & 2.58M & 1.19 & 12.39 & 5.51 $\pm$ 2.81 \\
SplashNet-mini (\textit{NeurIPS'25})~\cite{hadidi2026splashnet} & Split-and-share TDS conv. & 1.38M & 0.61 & 13.22 & 5.87 $\pm$ 3.04 \\
\addlinespace[2pt]
Mehlman et al.: Tiny (\textit{TMLR'25})~\cite{mehlman2025scaling} & Conv. + Transformer & 2.20M & $\approx$162$^{*}$ & 9.7 $\pm$ 0.13 & -- \\
Mehlman et al.: Small (\textit{TMLR'25})~\cite{mehlman2025scaling} & Conv. + Transformer & 5.40M & $\approx$312$^{*}$ & 7.9 $\pm$ 0.06 & -- \\
Mehlman et al.: Large (\textit{TMLR'25})~\cite{mehlman2025scaling} & Conv. + Transformer & 109.00M & $\approx$5440$^{*}$ & 6.8 $\pm$ 0.07 & -- \\
\addlinespace[2pt]
TC+S4D: small (\textit{BSPC'26})~\cite{ortone2026efficient} & Temporal conv. + S4D & 0.39M & 0.013 & 9.52 $\pm$ 0.09 & 4.25 $\pm$ 0.04 \\
TC+S4D: medium (\textit{BSPC'26})~\cite{ortone2026efficient} & Temporal conv. + S4D & 0.69M & 0.032 & 8.42 $\pm$ 0.04 & 3.79 $\pm$ 0.04 \\
S4D: large (\textit{BSPC'26})~\cite{ortone2026efficient} & S4D & 1.28M & 0.18 & 6.97 $\pm$ 0.05 & 3.48 $\pm$ 0.04 \\
\addlinespace[2pt]
Gowda \& Miller (\textit{ACL Findings'26})~\cite{gowda2026non}$^{\dagger}$ & Diagonalized SPD + TDS conv. & -- & -- & 14.03 $\pm$ 5.27 & 7.95 $\pm$ 4.54 \\
\midrule
\rowcolor{oursgreen}\textbf{TypeBridge-Tiny (Ours)} & \textbf{AW + Graph + SSM + KD} & \textbf{0.65M} & \textbf{0.0665} & \textbf{8.15 $\pm$ 3.55} & \textbf{3.54 $\pm$ 1.67} \\
\rowcolor{oursgreen}\textbf{TypeBridge (Ours)} & \textbf{AW + Graph + SSM} & \textbf{4.96M} & \textbf{0.230} & \textbf{6.97 $\pm$ 2.88} & \textbf{3.24 $\pm$ 1.38} \\
\bottomrule
\end{tabular}

\vspace{2pt}
\begin{minipage}{\textwidth}
\centering\footnotesize
$^{*}$ Not reported in the original paper; estimated by Ortone et al.~\cite{ortone2026efficient} at a 100 Hz output rate (Large: computed by us following the same method).\par
$^{\dagger}$ Gowda and Miller train a separate model from scratch for each user; SPD denotes symmetric positive definite.\par
\end{minipage}
\end{table*}

Fig.~\ref{fig:decoding_examples} shows examples of TypeBridge's test-set transcriptions, including spaces and editing keys. Personalization reduces errors in the greedy output, and language-model decoding corrects further errors. 

Table~\ref{tab:generic_results} shows that TypeBridge improves continuous typing recognition for unseen users. The full model achieves a greedy CER of 35.90\%, reducing the error by 8.88 percentage points compared with SplashNet and 6.80 points compared with S4D-large. With the 6-gram language model, its CER falls to 27.08\%, improving on the two models by 8.59 and 6.92 points, respectively. The gains hold under both decoding settings. TypeBridge-Tiny also achieves 39.01\% greedy CER and 30.23\% with the language model, providing a smaller model for cross-user recognition.

TypeBridge also offers a favorable accuracy--computation trade-off compared with the Transformer models of Mehlman et al. Its greedy CER of 35.90\% matches the 35.9\% reported for the 2.2M-parameter Tiny Transformer. TypeBridge has an amortized neural cost of 0.230~GMAC/s, while the Tiny Transformer is estimated at about 162~GMAC/s under 100-Hz full-window recomputation, about 704 times TypeBridge's estimate. Scaling the Transformer to 109M parameters reduces CER by 5.4 percentage points to 30.5\%, while its estimated computation increases by approximately 34 times to 5,440~GMAC/s. This balance between recognition accuracy and computational cost makes TypeBridge a promising choice for continuous text input on wearable consumer devices.

Under personalization, TypeBridge reaches 6.97\% greedy CER and 3.24\% with the language model, as shown in Table~\ref{tab:personalized_results}. Its greedy CER matches S4D-large, while its language-model-assisted CER is 0.24 percentage points lower than S4D-large's 3.48\%. The smaller TypeBridge-Tiny reaches 8.15\% and 3.54\%, respectively. Both TypeBridge variants benefit from user-specific adaptation, while the full model achieves higher accuracy.

\subsection{Effect of Adaptive Whitening}
\label{sec:whitening_results}

AW is designed to reduce recording-dependent signal variation before spatial encoding. Fig.~\ref{fig:aw_tsne} compares the distributions of training samples and samples from two unseen users before and after AW. Before adaptation, the unseen-user samples form distinct clusters near the edge of the training distribution. After AW, Subject~2's samples become more interspersed with the training samples. Subject~1 also shows some overlap, although many of its samples remain concentrated in a separate region. These changes illustrate how adapting channel statistics can bring unseen-user signals closer to the training distribution before they are processed by the shared spatial encoder.

\subsection{Accuracy--Computation Trade-off}
\label{sec:efficiency_results}

\begin{figure}[!t]
\centering
\includegraphics[width=0.95\linewidth]{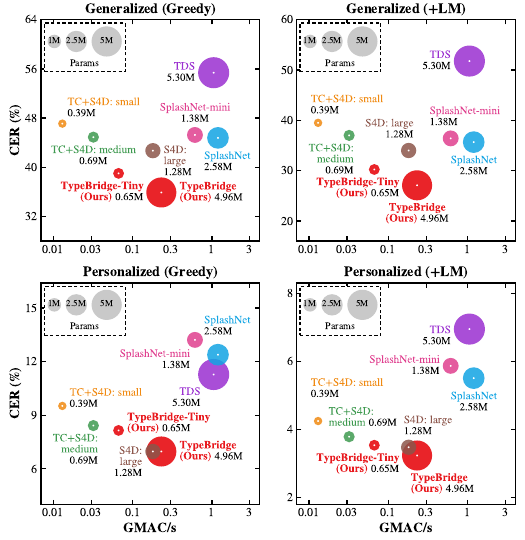}
\caption{Accuracy--computation trade-offs under generalized and personalized settings, with greedy and 6-gram LM decoding.}
\label{fig:accuracy_compute}
\end{figure}

Fig.~\ref{fig:accuracy_compute} compares recognition accuracy and neural computation across generalized and personalized settings. Compared with SplashNet, the full TypeBridge model reduces computation from 1.19 to 0.230~GMAC/s, an 81\% reduction, while achieving lower CER in all four settings. TypeBridge has 4.96M parameters, compared with 2.58M for SplashNet, yet requires fewer operations for continuous decoding. Parameter count alone therefore does not determine computational cost.

The two TypeBridge variants provide options for different computation budgets. TypeBridge-Tiny reduces computation by approximately 71\% relative to the full model, from 0.230 to 0.0665~GMAC/s. Its generalized greedy CER increases from 35.90\% to 39.01\%, and its LM-assisted CER increases from 27.08\% to 30.23\%. Compared with S4D-large, the best-performing resource-efficient baseline in Fig.~\ref{fig:accuracy_compute}, TypeBridge-Tiny reduces generalized CER by 3.69 percentage points with greedy decoding and 3.77 percentage points with LM-assisted decoding, while using approximately 63\% less computation. TypeBridge-Tiny has 0.65M parameters, close to TC+S4D-medium's 0.69M, but reduces generalized CER by 5.89 and 6.77 percentage points under greedy and language-model-assisted decoding.

\subsection{Ablation Study}
\label{sec:ablation_results}

\begin{table}[!t]
\centering
\caption{Cumulative ablation of TypeBridge on the \textnormal{\textit{emg2qwerty}} test set.}
\label{tab:ablation}
\footnotesize
\setlength{\tabcolsep}{5pt}
\renewcommand{\arraystretch}{1.08}
\begin{tabular}{@{}l c c l l@{}}
\toprule
\textbf{Variant} & \textbf{Greedy} & \textbf{+LM} & $\Delta_{\mathrm{greedy}}$ & $\Delta_{\mathrm{LM}}$ \\
\midrule
\multicolumn{5}{@{}l}{\textit{Generalized}} \\
\rowcolor{oursgreen}TypeBridge & \textbf{35.90} & \textbf{27.08} & \multicolumn{1}{c}{--} & \multicolumn{1}{c}{--} \\
\quad $-$\,AW & 42.04 & 34.06 & +6.14 & +6.98 \\
\quad $-$\,AW $-$\,CycleGraph & 43.87 & 35.97 & +7.97 & +8.89 \\
\quad $-$\,AW $-$\,CycleGraph $-$\,GA & 45.29 & 37.73 & +9.39 & +10.65 \\
\midrule
\multicolumn{5}{@{}l}{\textit{Personalized}} \\
\rowcolor{oursgreen}TypeBridge & \textbf{6.97} & \textbf{3.24} & \multicolumn{1}{c}{--} & \multicolumn{1}{c}{--} \\
\quad $-$\,AW & 8.04 & 3.66 & +1.07 & +0.42 \\
\quad $-$\,AW $-$\,CycleGraph & 8.91 & 4.15 & +1.94 & +0.91 \\
\quad $-$\,AW $-$\,CycleGraph $-$\,GA & 10.47 & 4.60 & +3.50 & +1.36 \\
\bottomrule
\end{tabular}

\vspace{2pt}
\begin{minipage}{\columnwidth}
\centering\footnotesize
All ablated variants differ significantly from the full model (two-sided Wilcoxon signed-rank test over the eight test users, $p<0.01$).\par
\end{minipage}

\vspace{10pt}
\centering
\includegraphics[width=0.95\linewidth]{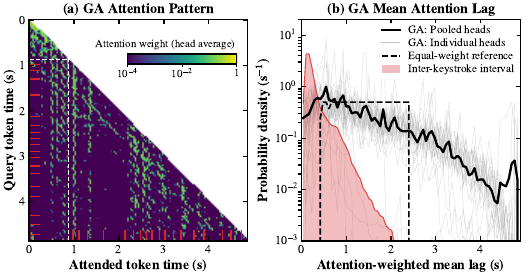}
\captionof{figure}{GA attention analysis. (a) Attention averaged over eight heads; red ticks mark keystrokes. (b) Pooled and per-head mean-lag distributions on the development set across three seeds, alongside the equal-weight reference and inter-keystroke interval distribution.}
\label{fig:ga_analysis}
\end{table}

Table~\ref{tab:ablation} evaluates TypeBridge by progressively removing AW, CycleGraph, and GA. Removing AW increases generalized greedy CER by 6.14 percentage points, from 35.90\% to 42.04\%, while personalized CER increases by 1.07 points. The larger increase for unseen users highlights the role of AW in reducing cross-user signal variation. Further removing CycleGraph raises generalized CER to 43.87\% and personalized CER to 8.91\%, indicating that spatial encoding remains useful even without AW. Finally, removing GA from the model without AW and CycleGraph increases generalized CER from 43.87\% to 45.29\% and personalized CER from 8.91\% to 10.47\%. This increase supports the role of GA in integrating temporal context for typing recognition. The same ordering holds with language-model decoding.

Fig.~\ref{fig:ga_analysis} further illustrates how GA uses temporal context. In the example window, successive queries attend to selected earlier tokens. Across heads and seeds on the development set, the median attention-weighted lag for each head ranges from 0.48 to 1.86~s, compared with a median inter-keystroke interval of 0.168~s. This suggests that GA can draw on activity spanning multiple keystrokes, providing broader context for interpreting overlapping muscle signals. The lag distributions also vary across heads, indicating that they use context at different temporal distances.

\section{Conclusion}
\label{sec:conclusion}

We presented TypeBridge for accurate and efficient continuous sEMG typing across users. TypeBridge combines adaptive whitening with position-preserving cycle-graph encoding to reduce signal variation while retaining spatial information. A duration-aware Mamba-2 backbone and gated attention then model typing activity over time. On the \textit{emg2qwerty} test set, TypeBridge achieves 27.08\% cross-user and 3.24\% personalized CER with language-model decoding, at an amortized neural cost of 0.230~GMAC/s. Cumulative ablations show the effect of progressively removing the main components, while TypeBridge-Tiny offers an alternative for lower computation budgets. These results demonstrate the value of combining signal adaptation, electrode geometry, and temporal modeling, providing a foundation for continuous text input on wearable consumer devices.

\section*{Acknowledgments}
This work was supported by the Waseda Research Institute for Science and Engineering, and JST BOOST under Grant Number JPMJBS2429.

\bibliographystyle{IEEEtran}
\bibliography{reference}

@misc{ubrani2026smart,
  author={Ubrani, Jitesh},
  title={Smart Glasses Surge: The {XR} Market Is Rewriting Its Own Rules},
  howpublished={IDC},
  month=jun,
  year={2026},
  url={https://www.idc.com/resource-center/blog/smart-glasses-surge-the-xr-market-is-rewriting-its-own-rules/},
  note={Accessed: Oct. 28, 2026}
}

@misc{apple2026gestures,
  author={{Apple}},
  title={Use gestures with {Apple Vision Pro}},
  howpublished={Apple Support},
  month=oct,
  year={2026},
  url={https://support.apple.com/en-us/117741},
  note={Accessed: Oct. 28, 2026}
}

@misc{meta2025display,
  author={{Meta}},
  title={{Meta Ray-Ban Display}: {AI} Glasses With an {EMG} Wristband},
  howpublished={Meta Newsroom},
  month=sep,
  year={2025},
  url={https://about.fb.com/news/2025/09/meta-ray-ban-display-ai-glasses-emg-wristband/},
  note={Accessed: Oct. 28, 2026}
}

@article{levy2026noninvasive,
  author={L{\'e}vy, Jarod and Zhang, Mingfang and Pinet, Svetlana and Rapin, J{\'e}r{\'e}my and Banville, Hubert and {d'Ascoli}, St{\'e}phane and King, Jean-R{\'e}mi},
  title={Noninvasive decoding of typed sentences from human brain activity},
  journal={Nature Neuroscience},
  volume={29},
  number={10},
  pages={2438--2444},
  year={2026},
  doi={10.1038/s41593-026-02303-2}
}

@article{sivakumar2024emg2qwerty,
  title={{emg2qwerty}: A large dataset with baselines for touch typing using surface electromyography},
  author={Sivakumar, Viswanath and Seely, Jeffrey and Du, Alan and Bittner, Sean R and Berenzweig, Adam and Bolarinwa, Anuoluwapo and Gramfort, Alexandre and Mandel, Michael I},
  journal={Advances in Neural Information Processing Systems},
  volume={37},
  pages={91373--91389},
  year={2024}
}

@inproceedings{graves2006connectionist,
  title={Connectionist temporal classification: labelling unsegmented sequence data with recurrent neural networks},
  author={Graves, Alex and Fern{\'a}ndez, Santiago and Gomez, Faustino and Schmidhuber, J{\"u}rgen},
  booktitle={Proceedings of the 23rd International Conference on Machine Learning},
  pages={369--376},
  year={2006},
  doi={10.1145/1143844.1143891}
}

@article{hadidi2026splashnet,
  title={{SplashNet}: Split-and-Share Encoders for Accurate and Efficient Typing with Surface Electromyography},
  author={Hadidi, Nima and Chan, Jason and Feghhi, Ebrahim and Kao, Jonathan},
  journal={Advances in Neural Information Processing Systems},
  volume={38},
  pages={166117--166141},
  year={2025}
}

@article{mehlman2025scaling,
  title={Scaling and Distilling Transformer Models for {sEMG}},
  author={Mehlman, Nicholas and Gagnon-Audet, Jean-Christophe and Shvartsman, Michael and Niu, Kelvin and Miller, Alexander H and Sodhani, Shagun},
  journal={Transactions on Machine Learning Research},
  year={2025},
  note={arXiv:2507.22094}
}

@article{ortone2026efficient,
  title={Efficient {sEMG} decoding with hybrid, multi-timescale neural networks},
  author={Ortone, Andrea and Fabre, Maxime and Massa, Riccardo and Mazzoni, Alberto and Desoli, Giuseppe and Oddo, Calogero Maria and Neftci, Emre},
  journal={Biomedical Signal Processing and Control},
  volume={128},
  pages={111215},
  year={2026},
  publisher={Elsevier},
  doi={10.1016/j.bspc.2026.111215}
}

@article{botros2025crossuser,
  title={From zero- to few-shot: deep temporal learning of wrist {EMG} enables scalable cross-user gesture recognition},
  author={Botros, Fady S and Williams, Heather E and Phinyomark, Angkoon and Scheme, Erik J},
  journal={Journal of Neural Engineering},
  volume={22},
  number={5},
  pages={056018},
  year={2025},
  doi={10.1088/1741-2552/ae08eb}
}

@article{mehrabi2026snn,
  title={Hardware-Based Spiking Neural Network for Real-Time Hand Gesture Recognition Using {MYO} Armband {EMG} Sensor},
  author={Mehrabi, Ali and Gargiulo, Gaetano},
  journal={IEEE Transactions on Consumer Electronics},
  volume={72},
  number={3},
  pages={7752--7754},
  year={2026},
  doi={10.1109/TCE.2026.3658531}
}

@inproceedings{saponas2008demonstrating,
  title={Demonstrating the feasibility of using forearm electromyography for muscle-computer interfaces},
  author={Saponas, T Scott and Tan, Desney S and Morris, Dan and Balakrishnan, Ravin},
  booktitle={Proceedings of the SIGCHI Conference on Human Factors in Computing Systems},
  pages={515--524},
  year={2008},
  doi={10.1145/1357054.1357138}
}

@inproceedings{saponas2009enabling,
  title={Enabling always-available input with muscle-computer interfaces},
  author={Saponas, T Scott and Tan, Desney S and Morris, Dan and Balakrishnan, Ravin and Turner, Jim and Landay, James A},
  booktitle={Proceedings of the 22nd Annual ACM Symposium on User Interface Software and Technology},
  pages={167--176},
  year={2009},
  doi={10.1145/1622176.1622208}
}

@inproceedings{saponas2010making,
  title={Making muscle-computer interfaces more practical},
  author={Saponas, T Scott and Tan, Desney S and Morris, Dan and Turner, Jim and Landay, James A},
  booktitle={Proceedings of the SIGCHI Conference on Human Factors in Computing Systems},
  pages={851--854},
  year={2010},
  doi={10.1145/1753326.1753451}
}

@inproceedings{yang2018armin,
  title={{ArmIn}: Explore the feasibility of designing a text-entry application using {EMG} signals},
  author={Yang, Qiang and Zou, Yongpan and Zhao, Meng and Lin, Jiawei and Wu, Kaishun},
  booktitle={Proceedings of the 15th EAI International Conference on Mobile and Ubiquitous Systems: Computing, Networking and Services},
  pages={117--126},
  year={2018},
  doi={10.1145/3286978.3287030}
}

@article{crouch2021natural,
  title={Natural typing recognition via surface electromyography},
  author={Crouch, Michael S and Zheng, Mingde and Eggleston, Michael S},
  journal={arXiv preprint arXiv:2109.10743},
  year={2021}
}

@article{shatilov2022myokey,
  title={{MyoKey}: Inertial motion sensing and gesture-based {QWERTY} keyboard for extended realities},
  author={Shatilov, Kirill A. and Kwon, Young D. and Lee, Lik-Hang and Chatzopoulos, Dimitris and Hui, Pan},
  journal={IEEE Transactions on Mobile Computing},
  volume={22},
  number={8},
  pages={4807--4821},
  year={2023},
  publisher={IEEE},
  doi={10.1109/TMC.2022.3156939}
}

@article{yang2024emgbench,
  title={{EMGBench}: Benchmarking out-of-distribution generalization and adaptation for electromyography},
  author={Yang, Jehan and Soh, Maxwell and Lieu, Vivianna and Weber, Douglas J and Erickson, Zackory},
  journal={Advances in Neural Information Processing Systems},
  volume={37},
  pages={50313--50342},
  year={2024},
  doi={10.52202/079017-1593}
}

@article{salter2024emg2pose,
  title={{emg2pose}: A large and diverse benchmark for surface electromyographic hand pose estimation},
  author={Salter, Sasha and Warren, Richard and Schlager, Collin and Spurr, Adrian and Han, Shangchen and Bhasin, Rohin and Cai, Yujun and Walkington, Peter and Bolarinwa, Anuoluwapo and Wang, Robert and others},
  journal={Advances in Neural Information Processing Systems},
  volume={37},
  pages={55703--55728},
  year={2024},
  doi={10.52202/079017-1770}
}

@article{xu2023cross,
  title={Cross-user electromyography pattern recognition based on a novel spatial-temporal graph convolutional network},
  author={Xu, Mengjuan and Chen, Xiang and Ruan, Yuwen and Zhang, Xu},
  journal={IEEE Transactions on Neural Systems and Rehabilitation Engineering},
  volume={32},
  pages={72--82},
  year={2024},
  publisher={IEEE},
  doi={10.1109/TNSRE.2023.3342050}
}

@inproceedings{dao2024transformers,
  title={Transformers are {SSMs}: Generalized models and efficient algorithms through structured state space duality},
  author={Dao, Tri and Gu, Albert},
  booktitle={Proceedings of the 41st International Conference on Machine Learning},
  series={Proceedings of Machine Learning Research},
  volume={235},
  pages={10041--10071},
  year={2024},
  publisher={PMLR}
}

@article{massa2023explainable,
  title={Explainable {AI}-powered graph neural networks for {HD} {EMG}-based gesture intention recognition},
  author={Massa, Silvia Maria and Riboni, Daniele and Nazarpour, Kianoush},
  journal={IEEE Transactions on Consumer Electronics},
  volume={70},
  number={1},
  pages={4499--4506},
  year={2024},
  publisher={IEEE},
  doi={10.1109/TCE.2023.3333421}
}

@inproceedings{vipulanandan2024graph,
  title={A graph neural network model for real-time gesture recognition based on {sEMG} signals},
  author={Vipulanandan, Pragatheeswaran and Premaratne, Kamal and Murthi, Manohar},
  booktitle={2024 46th Annual International Conference of the IEEE Engineering in Medicine and Biology Society (EMBC)},
  pages={1--6},
  year={2024},
  organization={IEEE},
  doi={10.1109/EMBC53108.2024.10781990}
}

@article{zhou2025hand,
  title={Hand gesture recognition from surface electromyography signals with graph convolutional network and attention mechanisms},
  author={Zhou, Hao and Le, Hoang Thanh and Zhang, Shen and Phung, Son Lam and Alici, Gursel},
  journal={IEEE Sensors Journal},
  volume={25},
  number={5},
  pages={9081--9092},
  year={2025},
  publisher={IEEE},
  doi={10.1109/JSEN.2025.3527918}
}

@inproceedings{gu2021efficiently,
  title={Efficiently modeling long sequences with structured state spaces},
  author={Gu, Albert and Goel, Karan and R{\'e}, Christopher},
  booktitle={International Conference on Learning Representations (ICLR)},
  year={2022}
}

@inproceedings{gu2023mamba,
  title={{Mamba}: Linear-time sequence modeling with selective state spaces},
  author={Gu, Albert and Dao, Tri},
  booktitle={Conference on Language Modeling (COLM)},
  year={2024}
}

@article{zhang2026emamba,
  title={{EMamba}: A {Mamba}-based framework for {EMG} gesture recognition via discriminative heatmap representations},
  author={Zhang, Kexin and Liu, Yinlong and Ferre, Manuel and Badesa, Francisco J},
  journal={Biomedical Signal Processing and Control},
  volume={121},
  pages={110296},
  year={2026},
  publisher={Elsevier},
  doi={10.1016/j.bspc.2026.110296}
}

@article{lee2026myocodec,
  title={{MyoCodec}: A Streaming Neural Codec for Electromyography},
  author={Lee, Jihwan and Avramidis, Kleanthis and Lee, Junhyeok and Feng, Tiantian and Dehak, Najim and Narayanan, Shrikanth},
  journal={arXiv preprint arXiv:2609.36687},
  year={2026}
}

@inproceedings{gowda2026non,
  title={Non-invasive electromyographic speech neuroprosthesis: a geometric perspective},
  author={Gowda, Harshavardhana T and Miller, Lee M},
  booktitle={Findings of the Association for Computational Linguistics: ACL 2026},
  pages={11636--11650},
  year={2026}
}

@article{lee2025emggraph,
  title={Decoding Gestures in Electromyography: Spatiotemporal Graph Neural Networks for Generalizable and Interpretable Classification},
  author={Lee, Hunmin and Jiang, Ming and Yang, Jinhui and Yang, Zhi and Zhao, Qi},
  journal={IEEE Transactions on Neural Systems and Rehabilitation Engineering},
  volume={33},
  pages={404--419},
  year={2025},
  doi={10.1109/TNSRE.2024.3523943}
}

@article{armband2024spatial,
  title={A Novel Multi-Feature Fusion Network With Spatial Partitioning Strategy and Cross-Attention for Armband-Based Gesture Recognition},
  author={Hu, Fo and Qian, Mengyuan and He, Kailun and Zhang, Wen-An and Yang, Xusheng},
  journal={IEEE Transactions on Neural Systems and Rehabilitation Engineering},
  volume={32},
  pages={3878--3890},
  year={2024},
  doi={10.1109/TNSRE.2024.3487216}
}

@inproceedings{shabanpour2025moemba,
  title={{MoEMba}: A {Mamba}-based Mixture of Experts for High-Density {EMG}-based Hand Gesture Recognition},
  author={Shabanpour, Mehran and Laamerad, Kasra and Khademi, Sadaf and Mohammadi, Arash},
  booktitle={2025 47th Annual International Conference of the IEEE Engineering in Medicine and Biology Society (EMBC)},
  pages={1--6},
  year={2025},
  doi={10.1109/EMBC58623.2025.11254323}
}

@article{sun2026mamba,
  title={Bidirectional {Mamba}-Based Continuous Prediction of Human Motion Intention Using Multisource Information Fusion},
  author={Sun, Tairen and Zhang, Jinghao and Yang, Hongjun and Yang, Jiantao and Cheng, Long},
  journal={IEEE Transactions on Automation Science and Engineering},
  volume={23},
  pages={212--221},
  year={2026},
  doi={10.1109/TASE.2025.3637151}
}

@article{li2026realtimesemg,
  author={Li, Hongxin and Zhong, Qian and Tang, Jingsheng and Yan, Lingfeng and Dai, Wei and Liu, Yaru and Zhou, Zongtan},
  title={Real-Time Gesture Recognition Using Multi-Channel {sEMG} Signals With Spatial-Temporal Spiking Neural Network},
  journal={IEEE Transactions on Circuits and Systems II: Express Briefs},
  volume={73},
  number={8},
  pages={883--887},
  year={2026},
  doi={10.1109/TCSII.2026.3704078}
}

@article{wang2024electrodelocations,
  author={Wang, Hai and Li, Na and Gao, Xiaoyao and Jiang, Ning and He, Jiayuan},
  title={Analysis of Electrode Locations on Limb Condition Effect for Myoelectric Pattern Recognition},
  journal={Journal of NeuroEngineering and Rehabilitation},
  volume={21},
  number={1},
  pages={177},
  year={2024},
  doi={10.1186/s12984-024-01466-y}
}

@article{li2025gesturefree,
  author={Li, Hongxin and Tang, Jingsheng and Liu, Yaru and Xu, Xuechao and Dai, Wei and Xiao, Junhao and Lu, Huimin and Zhou, Zongtan},
  title={{sEMG}-Based Gesture-Free Hand Intention Recognition: System, Dataset, Toolbox, and Benchmark Results},
  journal={IEEE Transactions on Industrial Informatics},
  volume={21}, number={12}, pages={9574--9584}, year={2025}, doi={10.1109/TII.2025.3598513}
}

@inproceedings{olsen2025wristplacement,
  author={Olsen, Connor D. and Lewis, Samuel R. and Gubler, Joshua D. and Coleman, Mason K. and Davis, Tyler S. and George, Jacob A.},
  title={Centimeter Differences in Wrist Electrode Placement Significantly Impact Myoelectric Performance},
  booktitle={2025 47th Annual International Conference of the IEEE Engineering in Medicine and Biology Society (EMBC)},
  pages={1--7}, year={2025}, doi={10.1109/EMBC58623.2025.11253120}
}

@article{shi2024multiuser,
  author={Shi, Haojie and Jiang, Xinyu and Dai, Chenyun and Chen, Wei},
  title={{EMG}-Based Multi-User Hand Gesture Classification via Unsupervised Transfer Learning Using Unknown Calibration Gestures},
  journal={IEEE Transactions on Neural Systems and Rehabilitation Engineering},
  volume={32}, pages={1119--1131}, year={2024}, doi={10.1109/TNSRE.2024.3372002}
}

@article{rohr2025fmgemg,
  author={Rohr, Maurice and Haidamous, Jad and Sch{\"a}fer, Niklas and Schaumann, Stephan and Latsch, Bastian and Kupnik, Mario and Hoog Antink, Christoph},
  title={On the Benefit of {FMG} and {EMG} Sensor Fusion for Gesture Recognition Using Cross-Subject Validation},
  journal={IEEE Transactions on Neural Systems and Rehabilitation Engineering},
  volume={33}, pages={935--944}, year={2025}, doi={10.1109/TNSRE.2025.3543649}
}

@article{qiu2026distillation,
  author={Qiu, Fang and Dai, Chenyun and Liu, Xiaodong and Ye, Xinming},
  title={Knowledge Distillation for {sEMG}-Based Gesture Recognition: Enhancing Wearable {HMI} Systems with Lightweight Models},
  journal={Journal of Neural Engineering},
  volume={23}, number={4}, year={2026}, doi={10.1088/1741-2552/ae93f4}
}

@article{fasulo2026tinymyo,
  author={Fasulo, Matteo and Spacone, Giusy and Ingolfsson, Thorir Mar and Li, Yawei and Benini, Luca and Cossettini, Andrea},
  title={{TinyMyo}: A Tiny Foundation Model for Flexible {EMG} Signal Processing at the Edge},
  journal={IEEE Transactions on Biomedical Engineering},
  year={2026},
  doi={10.1109/TBME.2026.3736157}
}

@inproceedings{wu2026calibration,
  author={Wu, Chenhao and Peng, Dingjie and Kireev, Ruslan and Konishi, Satoshi and Kameyama, Wataru and Liu, Jiang},
  title={Calibration before Recognition: Sensor-Level Domain Generalization for Cross-Session {HD-sEMG} Gesture Recognition},
  booktitle={Proceedings of the 35th ACM International Conference on Information and Knowledge Management},
  series={CIKM '26},
  pages={7952--7956},
  numpages={5},
  year={2026},
  publisher={Association for Computing Machinery},
  address={New York, NY, USA},
  location={Rome, Italy},
  isbn={9798400725395},
  doi={10.1145/3799682.3839941}
}

@article{wu2026myoflow,
  title={{MyoFlow}: Anchor-Tied Rectified Flow for {HD-sEMG} Gesture Recognition Across Sessions and Subjects},
  author={Wu, Chenhao and Peng, Dingjie and Zhang, Zhihe and Funabashi, Satoshi and Konishi, Satoshi and Yang, Wuqiang and Onoda, Hiroshi and Washizaki, Hironori and Liu, Jiang},
  journal={arXiv preprint arXiv:2609.17194},
  year={2026}
}

\end{document}